Prof. Dr. Lic. Cristian von Matuschka – Montevideo 127 – Mendoza - Argentina
National University of Cuyo – Faculty of Philosophy and Letters
e-mail: cristian.von@uncuyo.edu.ar

# An ISO 23053:2023 inspired framework for analysing computational models and simulations related to economics.

Abstract

A recent phenomenon in computational modelling is the lack of replicability and comparability of studies. The main objective of this work is to determine if the same can be determined in economic sciences circumscribed to scientific articles published during 2025 in the repository JSTOR. It is studied whether the works have replicability and comparability following a framework inspired by ISO 23053:2023. The main result is to demonstrate that the studied population possesses a high degree of comparability and replicability achieved by following standards.

# INTRODUCTION

For much of the twentieth century, a scientific experiment could be described through a relatively explicit protocol: materials, instruments, conditions and procedure.

Demetrescu et al. (2022) present an approximate index of the size of the computer science research community. The 1991 value is set to 1; for 2020 the study reports growth of roughly tenfold (see Figure 1). That figure shows a different situation: the scientific result depends not only on the method described in an article, but also on the code, the data, the parameters, the libraries, the compiler, the hardware and the execution environment.

Figure 1: Expansion of computer science research, 1991–2020.

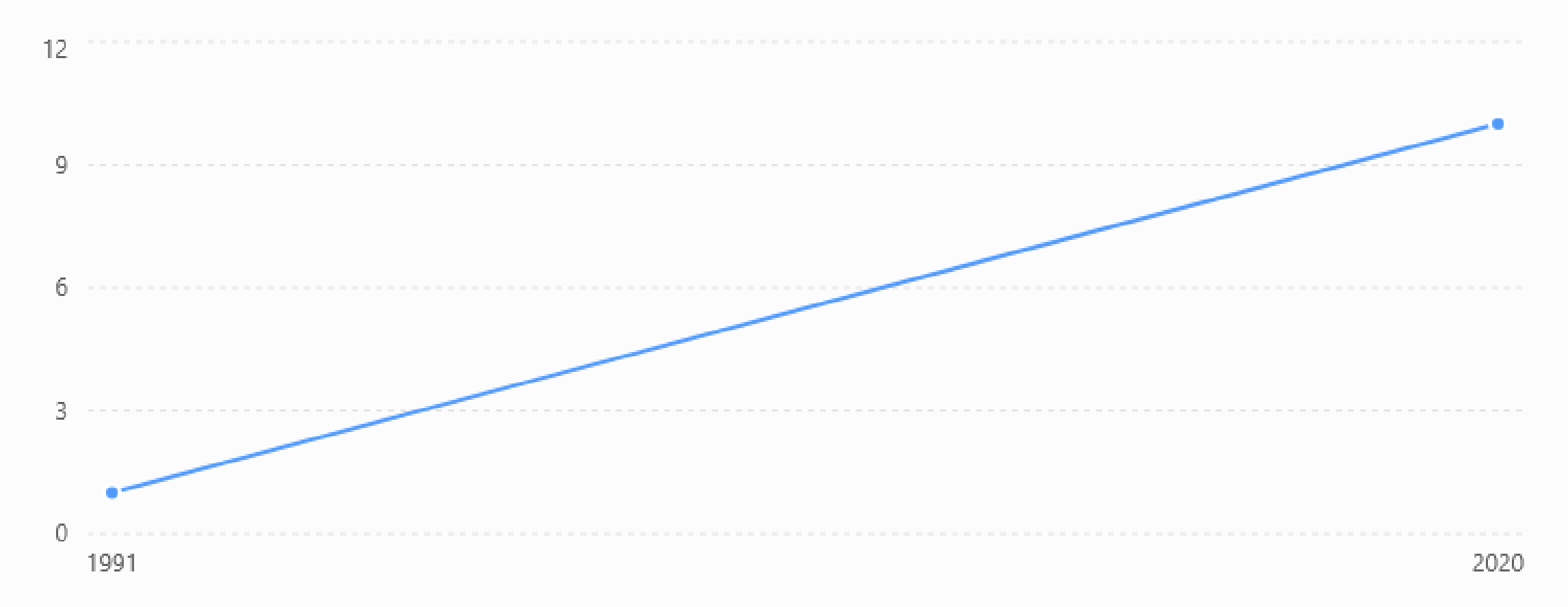

Source: Demetrescu, Finocchi, Ribichini & Schaerf (2022).

A key example is the precedent of the work of Jon Claerbout and Martin Karrenbach (1992) in computational geophysics, where the idea became popular that computational results should be accompanied by the elements needed to rerun the analysis. This tradition became one of the roots of the modern concept of *reproducible research*. A fundamental question then arises:

**If two researchers implement an algorithm and obtain different results, which result is valid?**

The question evolves into the problems raised in the article by Crosetto et al. (2018). It explicitly defines that replicability/reproducibility exists if an independent researcher can carry out the experiment again (whether with similar or identical tools) and obtain consistent results.

It then states that comparability exists if a researcher can fairly compare the results of two algorithms, systems or models even if they were evaluated under different conditions.

This second problem (comparability) is especially important in computer science because much research has a structure of the type: “Our algorithm achieves 95% accuracy and outperforms method X, which achieves 91%.” But for that claim to be scientifically valid, one must ask:

**Did they use exactly the same data?**

**The same *dataset*?**

**The same training/test split?**

**The same evaluation criteria?**

**The same hyperparameters?**

**The same *hardware*?**

**The same *software* version?**

**Were enough runs executed?**

**Was the variability reported?**

**Was the reference method (*baseline*) reimplemented, or were its results taken from another publication?**

This is where comparability appears as a methodological problem. The discussion gained great force during the 2010s, since it is not an exclusively computational phenomenon. It arose initially from a much broader concern about the reliability of scientific results.

For example, the paper “*Deep Reinforcement Learning that Matters*” by Henderson et al. (2018) showed that small experimental differences could produce important differences in the reported results. Henderson et al. show that even if you can rerun an algorithm, you still need adequate experimental conditions to be able to claim that two results are comparable (see Figure 2).

Figure 2: Diagram of comparability and reproducibility in computer science.

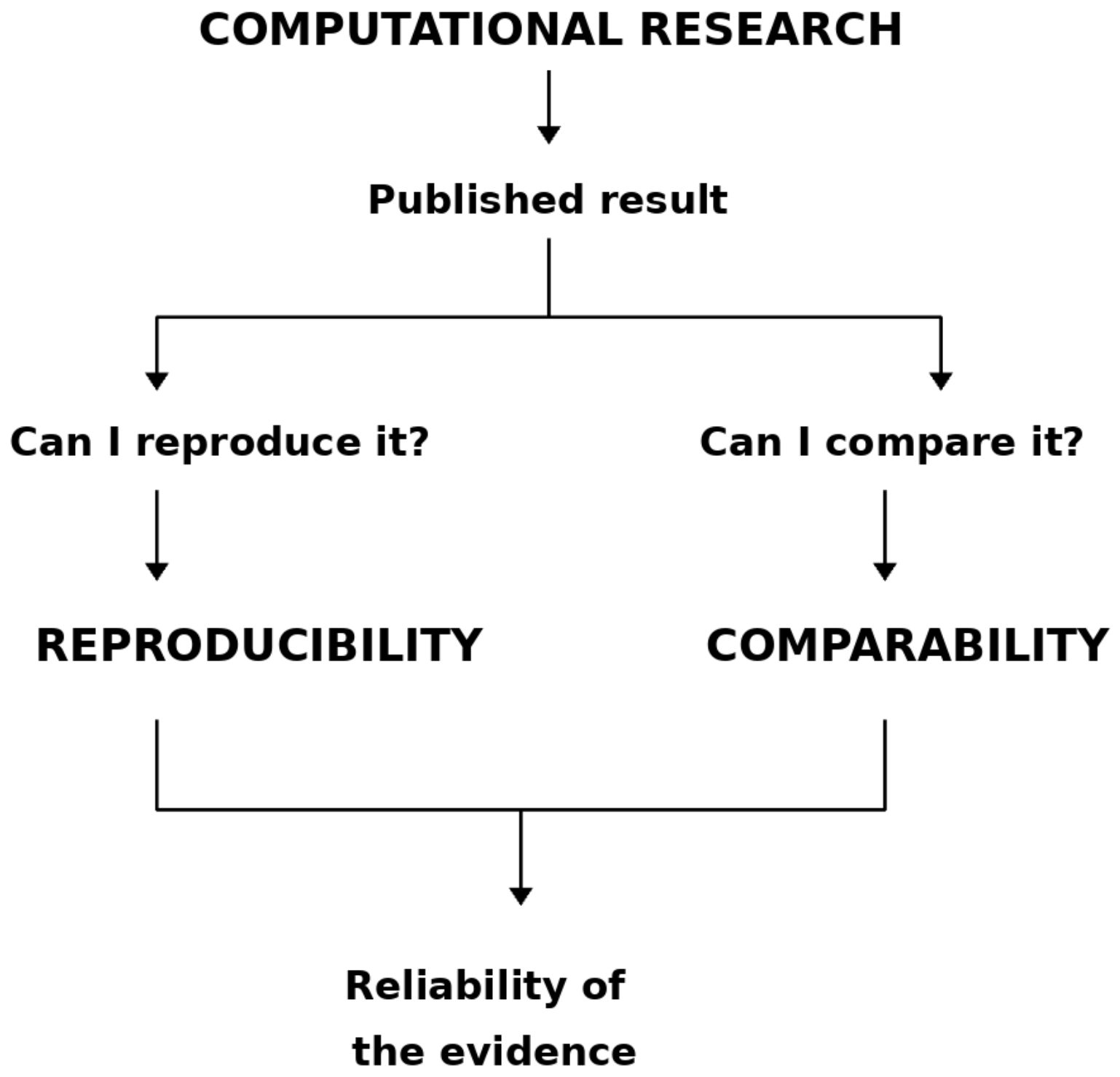

Source: modified from Henderson et al. (2018).

The problem has now shifted from the mere repetition of experiments to a broader question: “can we verify, compare and accumulate knowledge from computational results produced by different researchers?”

This includes issues such as: code availability; data availability; experimental documentation; version control; reproducible environments; containers; random seeds; standardized *benchmarks*; *baselines*; metrics; confidence intervals; variability between runs; experimental protocols and independent evaluation.

In computer science this is already a research area in its own right. The *Association for Computing Machinery* (ACM) created a conference series called *Conference on Reproducibility and Replicability* (ACM REP), whose first edition was held in 2023. Furthermore, some of the proposals relevant to this study were:

- Kapoor & Narayanan (2023), probably the most cited reference on the subject. They surveyed 17 scientific fields where “*data leakage*” errors were found that collectively affected 294 papers, in some cases leading to highly over-optimistic conclusions. As a case study they carried out a replication exercise in an area of political economy—civil war prediction—and found that all the papers claiming that complex *machine learning* models outperformed logistic regression failed when attempts were made to reproduce them because of data *leakage*, and that the complex models did not perform substantially better than statistical models from decades ago.

- Semmelrock et al. (2025) point out that the lack of standardized evaluation methods means that the reported performance of *machine learning* models is often excessively optimistic, and they document technical, methodological and cultural causes of low reproducibility.
- Desai et al. (2025) propose a conceptual framework to distinguish repeatability, reproducibility and replicability, precisely because terminological confusion aggravates the problem in *machine learning*.

## RESEARCH PROBLEM AND OBJECTIVES

The problem of this research is related to the one raised by Fagiolo et al. (2007) when discussing the heterogeneity of agent-based models. The authors maintain that the contributions of such models to the field of microeconomics are hardly comparable with one another. The proposal in this regard is to follow a standard that serves as a quality guarantee for the models.

This leads to the need to define in which models these problems occur. Russell & Norvig (2021) help to differentiate the different models.

- Artificial Intelligence (AI): here the authors do not give a single closed definition; they organize the field along two axes — thinking vs. acting, and like a human vs. rationally — which produce 4 historical approaches: (1) acting humanly (Turing test), (2) thinking humanly (cognitive modeling), (3) thinking rationally (laws of thought), (4) acting rationally (rational agent). They explicitly adopt approach (4): they define AI as the study of agents that receive percepts from the environment and perform actions.
- Agent / Rational agent (AB): an agent is anything that perceives its environment through sensors and acts upon it through actuators. Five traits characterize it: it operates autonomously, perceives its environment, persists over time, adapts to change, and creates and pursues goals. A rational agent is one that acts to achieve the best expected outcome given its goals and the available information.
- *Deep Learning* (DL): they present the concept as a family of machine learning (ML) models based on multi-layer (“deep”) neural networks, capable of learning hierarchical representations of data directly from high-dimensional inputs (images, text, audio), without a human having to manually design the *features*.

- *Reinforcement Learning* (RL): defined as the problem of an agent that must learn to behave in an environment from rewards (and punishments) received for its actions, without being explicitly told which actions are correct (unlike supervised learning).

In this study these definitions are adopted and, together with the contributions listed in the introduction, the following general problem is constructed:

**Are AI, AB, ML and RL models comparable and replicable with respect to one another?**

To delimit the analysis, a series of objectives is set out. Before defining them, their construction is justified.

The JSTOR repository (2024) was chosen because it is a non-profit digital library (part of ITHAKA) with more than 12 million articles, books and primary sources across some 75 disciplines. Its historical strength is the humanities and social sciences: history, sociology, literature, economics, political science, archaeology. The quality of the content is very high — these are peer-reviewed academic journals, scanned from the original, with clean metadata and reliable search.

The article by Makridakis, Assimakopoulos & Spiliotis (2018) studied the topic in models of the economic sciences. It concluded that replications account for only 9.4% of the empirical articles published in the two leading *forecasting* journals, and compares this with 18.1% for the American Economic Review. Of those replications, only 36.2% fully confirmed the original results, 44.7% partially confirmed them and 19.1% did not confirm them.

Based on the above, the following general objective (GO) is taken as the starting point:

“Determine the comparability and replicability of computational studies and models published by JSTOR during 2025 in the area of Economic Sciences”.

It should be clarified that specific objectives are stated. Their purpose is to reference the different studies and models. These are:

- SO1: Determine the comparability and replicability of studies and models based on artificial intelligence (AI).

- SO2: Determine the comparability and replicability of studies and models based on *machine learning* (ML).
- SO3: Determine the comparability and replicability of studies and models based on *reinforcement learning* (RL).
- SO4: Determine the comparability and replicability of agent-based (AB) studies and models.

## FORMULATION OF THE WORKING HYPOTHESIS AND ITS VARIABLES

It is necessary to formulate a working hypothesis as well as the variables to be studied. The null hypothesis is written as:

$\mathbf{H_0}$: comparability and replicability in computational studies and models published by JSTOR during 2025 in the area of economic sciences is high.

The study variables will be measured by means of a questionnaire to be defined in the “techniques used” section.

$\mathbf{V_1}$**:** replicability, represented by binary concepts of *pass/fail*.

$\mathbf{V_2}$**:** comparability, represented by binary concepts of *pass/fail*.

## METHODOLOGY

This work is methodologically defined as a study based on a literature review that follows the classification below:

- According to the type of information source (Zorrilla, 1993): it is called documentary (or bibliographic) research, because the data come from already existing sources (books, articles, reports) and not from direct observation or field experimentation.
- According to the methodological approach (Sampieri et al., 2014): qualitative, since it involves interpreting, comparing and synthesizing textual information. However, the study includes a meta-analysis (combining numerical results from several studies), so it takes on a quantitative component and is therefore mixed.

- According to the type of study (Sampieri et al., 2014): it is non-experimental because there is no intervention or control of variables by the researcher; only what already exists is analyzed.
- According to the level of depth/scope (Sampieri et al., 2014): it is explanatory/analytical since it seeks to relate variables or explain causes from what is found in the literature.
- According to the temporal design (Sampieri et al., 2014): it is retrospective, since it analyzes studies published in the past.

## TECHNIQUES USED

Access to the articles took place on 4 and 6 March 2026 from a terminal located at the Faculty of Philosophy and Letters of the National University of Cuyo. This terminal provides full access to the JSTOR database. The *inputs* used were:

- (artificial intelligence) AND (economics) AND (model) AND (2025),
- (agent based) AND (economics) AND (model) AND (2025),
- (machine learning) AND (economics) AND (model) AND (2025),
- (reinforcement learning) AND (economics) AND (model) AND (2025).

In all cases sorted from “most recent” to “oldest” and selecting only “journals”.

The questionnaire used to study each article consists of a version adapted to binary variables (*pass/fail*) of the questionnaire used by Kapoor & Narayanan (2023).

What makes this questionnaire particularly interesting is that it is based on ISO/IEC 23053:2023. The core of the international standard defines and describes the correct development process of a system (non-linear, with feedback loops) that includes: data acquisition, data preparation, model selection, training, evaluation and deployment. For each stage it specifies which functional components and what information must be documented (for example, in data acquisition: origin, collection method, legal/ethical constraints).

## EXPLANATION OF EACH ITEM

Below, each item of the questionnaire is expanded upon, along with how it is treated in each article.

Information about the article or report.

1) **DOI**: *Digital Object Identifier* is a unique and permanent alphanumeric code assigned to electronic documents, mainly scientific articles, books and journals.

2) **Compatible license**: Under which license(s) are the data and/or the model shared? Open licenses are sought. *Creative Commons* (CC) and *Massachusetts Institute of Technology* (MIT) allow you to do almost anything with the code; you only need to include the attribution notice. Apache 2.0 is similar to MIT but elaborates on patents and trademarks. GNU *General Public License* (GPL): A strong copyleft license. It requires that, if someone uses your code to create another program, that new program must also be free and use the same license.

   It is considered *fail* when the license is any other type of proprietary publisher license, such as *All Rights Reserved* or when no license is assigned. In these, the content is proprietary and no one else has permission to copy or modify it.

Scientific claim(s) of interest.

3) Does the article make a **generalizable claim** based on the model?

   Generalizable scientific claim: if it is stated in full, *pass*. If it is only discussed in general terms and/or there is insufficient detail in each of the claims, *fail*.

4) Is the scientific claim made about a **distribution or population** from which samples can be drawn? About the population or distribution: explanation of the sample used for the study, definition of the population, sample format. A difference between the population and the set from which the sample is drawn could highlight possible generalizability failures, which are related to, but distinct from *leakage*. According to Kaufman et al. (2011), in statistics and ML, *leakage* refers to the use of information during model training that would not be available at prediction time, which generates overly optimistic performance estimates, since the model appears to perform better during evaluation than it actually would in production. The core problem is that this type of leakage is usually subtle and indirect, which makes it hard to detect and eliminate, and can lead to choosing a suboptimal model that is actually worse than an alternative without *leakage*. Absence is a *fail*.

5) Does the scientific claim apply only to certain **subsets** of the distribution mentioned in 4)? Subsets of the distribution: if there are multiple subsets they must all be listed. Absence is a *fail*.

The split between training and test sets at all steps of model creation.

6) Was the **split of the dataset** into a test set and a training set explained? Split of the dataset into a test set and a training set: Absence could indicate that the model suffers from *leakage* due to *overfitting*. According to OVH (2026), *overfitting* occurs when a model learns the training data “too well”: instead of capturing the underlying patterns and relationships, it memorizes the specific nuances and noise present in that data. This happens because the model learns too much from the training data, including noise and outliers, so it performs very well in training but poorly on test data. Absence of explanation or incomplete explanation is a *fail*.

7) Are there **duplicates** in the dataset? Duplicates in the dataset: if they exist, details about them is a *pass*. If duplicates from the training set are included in the test set, the model could suffer from *leakage*. The higher the percentage of duplicates in the test set, the more serious the possible *leakage*.

8) Does the dataset have **dependencies**? Existence of dependencies: If dependencies across the training-test split are not addressed, the model could suffer from *leakage*. The greater the number of rows in the test set with dependencies, the more serious the *leakage*. Addressing them implies a *pass*.

9) Are all the **preprocessing steps** used in the creation of each model listed? For example, imputing missing data, normalizing feature values, selecting a subset of rows from the dataset to build the model. Listing is a *pass*.

10) How was the training-test split **observed** during each preprocessing stage? Training-test split during each preprocessing stage: If the training-test split is not maintained throughout all preprocessing steps, the model could suffer from *leakage*. Addressing it implies a *pass*.

11) Are all the **modeling steps** used to create the model listed? The modeling steps used to create the model usually include, for example, feature selection, parameter tuning, model selection. Listing is a *pass*.

12) How was the training-test split **observed** during each modeling step? Observance of the training-test split during each modeling step: If the training-test split is not maintained throughout all modeling steps, the model could suffer from *leakage*. Addressing it is a *pass*.

13) Are all the **evaluation** steps used to determine the model's performance listed? Enumeration of all the evaluation steps used to determine model performance includes, for example, *cross-validation* defined according to Mathworks (2026) as a technique for evaluating how well a model generalizes, without relying on a single training/test split. Or also *out-of-sample* testing, which consists of evaluating the model with data that were not part of the training/tuning process, to find out whether it really generalizes (Liang, 2025). Addressing it implies a *pass*.

14) How was the test-training split **observed** during each evaluation stage? Observance of the test-training split during each evaluation stage: If the training-test split is not maintained throughout all evaluation steps, the model could suffer from *leakage*. Addressing it is a *pass*.

The test set is drawn from the distribution of scientific interest.

15) Why is the test set **representative** of the population or distribution about which the study makes its scientific claims? Representativeness of the test set of the population or distribution about which the study makes its scientific claims: If the distribution of the test set differs from the scientific claim of interest (listed in 4)), the model could suffer from *leakage*. Addressing it implies a *pass*.

16) Is the process for selecting the test set explained, and why does it not introduce **selection bias** into the learning process? Process for selecting the test set and why this does not introduce selection bias into the learning process: Selection bias (for example, choosing only data from a certain geographic location, but expecting your model's performance to generalize to all locations) can lead to *leakage*. Addressing it is a *pass*.

17) In case the model is used to predict a **future outcome** of interest using past data: Is it detailed how the data in the training set are always from an earlier date than those in the test set? Detailing how the data in the training set are always from an earlier date than those in the test set: In predictions about future outcomes of interest, using data from the future to predict the past in the training set is a form of *leakage*. The data in the training set must always have earlier timestamps than those in the test set to avoid *leakage*. Addressing this issue implies a *pass*.

Each feature used in the model is legitimate for the task.

18) Are the features used in the model listed, together with an argument for their **legitimacy**? Features used in the model, together with an argument for their legitimacy: A legitimate feature is one that would be available when the model is used in the real world and is not an indicator of the predicted outcome. This list may also be included in an appendix with a reference to that relevant section. If the distribution of the test set differs from the scientific claim of interest (listed in 4)), the model could suffer from *leakage*. For example, “our model only uses data from the previous year as features. To predict in 2017, we only use lagged features from 2016. Since these features are always available before we want to make predictions using our model, none of these features can lead to *leakage*.”

It should be clarified that, in all cases, if the question does not apply to the model in question it is a *pass*. A question may not need that item when dealing with a qualitative or mixed study.

Below, a comparative table (Figure 3) is shown to display the relationship between the questionnaire objectives and their relevance to the variables.

Figure 3: Comparative table questionnaire/content/variables

| Items | Objective | Variables |
| --- | --- | --- |
| r1 | Information about the article or report. | $V_1$. |
| r2 | | |
| r3 | Scientific claim(s) of interest. | $V_1$. |
| r4 | | |
| r5 | | |
| c6 | The split between training and test sets at all steps of model creation. | $V_2$. |
| c7 | | |
| c8 | | |
| c9 | | |
| c10 | | |
| c11 | | |
| c12 | | |
| c13 | | |
| c14 | | |
| r15 | The test set is drawn from the distribution of scientific interest. | $V_1$. |
| r16 | | |
| r17 | | |
| r18 | Each feature used in the model is legitimate for the task. | $V_1$. |

Source: author's own elaboration, modified from Kapoor & Narayanan (2023).

## RESULTS

The database with the complete processing of the publications can be viewed in the appendix under the title “Database and R code”, and with that database the following descriptive statistics are calculated.

Figure 4: Relative frequency (% within each category).

| Item | RL % | ML % | AI % | AB % | Total % |
| --- | --- | --- | --- | --- | --- |
| r2 | 80.0 | 54.5 | 61.3 | 45.5 | 57.6 |
| r3 | 0.0 | 100.0 | 100.0 | 100.0 | 88.2 |
| r4 | 100.0 | 100.0 | 100.0 | 100.0 | 100.0 |
| r5 | 100.0 | 100.0 | 93.5 | 36.4 | 81.2 |
| r15 | 80.0 | 50.0 | 48.4 | 59.1 | 55.3 |
| r16 | 60.0 | 54.5 | 29.0 | 59.1 | 47.1 |
| r17 | 90.0 | 77.3 | 19.4 | 90.9 | 61.2 |
| r18 | 50.0 | 54.5 | 45.2 | 81.8 | 57.6 |
| c6 | 0.0 | 22.7 | 96.8 | 63.6 | 57.6 |
| c7 | 10.0 | 40.9 | 96.8 | 63.6 | 63.5 |
| c8 | 30.0 | 45.5 | 87.1 | 50.0 | 60.0 |
| c9 | 100.0 | 81.8 | 22.6 | 45.5 | 52.9 |
| c10 | 100.0 | 68.2 | 38.7 | 63.6 | 60.0 |
| c11 | 100.0 | 90.9 | 100.0 | 68.2 | 89.4 |
| c12 | 100.0 | 68.2 | 38.7 | 68.2 | 61.2 |
| c13 | 80.0 | 86.4 | 22.6 | 81.8 | 61.2 |
| c14 | 30.0 | 68.2 | 38.7 | 68.2 | 52.9 |
| n (records) | 10 | 22 | 31 | 22 | 85 |

Source: author's own elaboration.

Some data points stand out in the table. In the case of question three (r3), it is never met in *reinforcement learning* (RL), with 0%, but it is always met in *machine learning* (ML), artificial intelligence (AI) and agent-based models (AB). This is because the information needed in the RL articles on the generalizable claim is insufficient. This is the “polarizing” parameter, the largest gap in the whole table.

Question four (r4) is met in 100% of all groups. This indicates that there is always an explanation of the sample used for the study, a definition of the population and the sample format.

It is in r17 that AI diverges the most. The modeling applied to predict future states has only 19.4% *pass* (the lowest value in the entire table) versus 90% (RL) and 91% (AB).

There is an inverse pattern for comparability: in c9, c10 and c12. Here RL rises to 100%, but AI drops to 23–39%. That is, the group that dominates c6/c7 is the one that performs worst on c9/c10/c12, and vice versa. This suggests that these sets of parameters capture almost opposite characteristics between AI and RL.

In the dataset split (c6) and duplicates (c7), AI is strongly distinguished from the rest. AI hovers around 97% on both, while RL barely reaches 0–10% and ML 23–41%. These two parameters seem “typical” of AI and rare in RL/ML.

The total score (sum of the 17 parameters) does not match the parameter-by-parameter intuition.

Figure 5: Overall mean out of 17 and standard deviation.

| Group | Mean | Std. dev. |
| --- | --- | --- |
| ML | 11.64 | 1.36 |
| AB | 11.45 | 2.42 |
| RL | 11.10 | 1.52 |
| AI | 10.39 | 1.94 |

Source: author's own elaboration.

Although AI dominates in c6, c7, c8 and r5, it ends up with the lowest overall mean, because it sinks in c9, c10, c12, c13, r16 and r17. ML, by contrast, does not stand out in any individual parameter, but it is the most even, and ends up first in the total.

AB is the most heterogeneous group (std. dev. 2.42, the highest); its internal results vary more than in the other groups. ML is the most homogeneous (1.36).

An important caveat: RL has only n=10, the smallest group. There, each individual case moves the percentage by 10 points, so the 0%/100% values that appear in RL must be taken with caution since, with such a small sample, a single different case would change the picture considerably.

Figure 6 completes the picture with other descriptive statistics and Figure 7 graphs the statistics by means of *boxplots*.

Figure 6: Total score (0-17) by group

| **Statistic** | **Total** | **RL** | **ML** | **AI** | **AB** |
| --- | --- | --- | --- | --- | --- |
| Mean | 11.07 | 11.10 | 11.64 | 10.39 | 11.45 |
| Minimum | 7.00 | 9.00 | 9.00 | 7.00 | 7.00 |
| Maximum | 15.00 | 13.00 | 14.00 | 14.00 | 15.00 |
| Median | 11.00 | 11.50 | 12.00 | 11.00 | 12.00 |
| n (records) | 85 | 10 | 22 | 31 | 22 |

Source: author's own elaboration.

The group of agent-based models has the widest range (7 to 15, 8 points), which coincides with what we have already seen, that it is the most heterogeneous group (highest standard deviation). It coexists with very weak cases (7) and the best case in the entire sample (15).

Figure 7: *Boxplots* of descriptive statistics for each group.

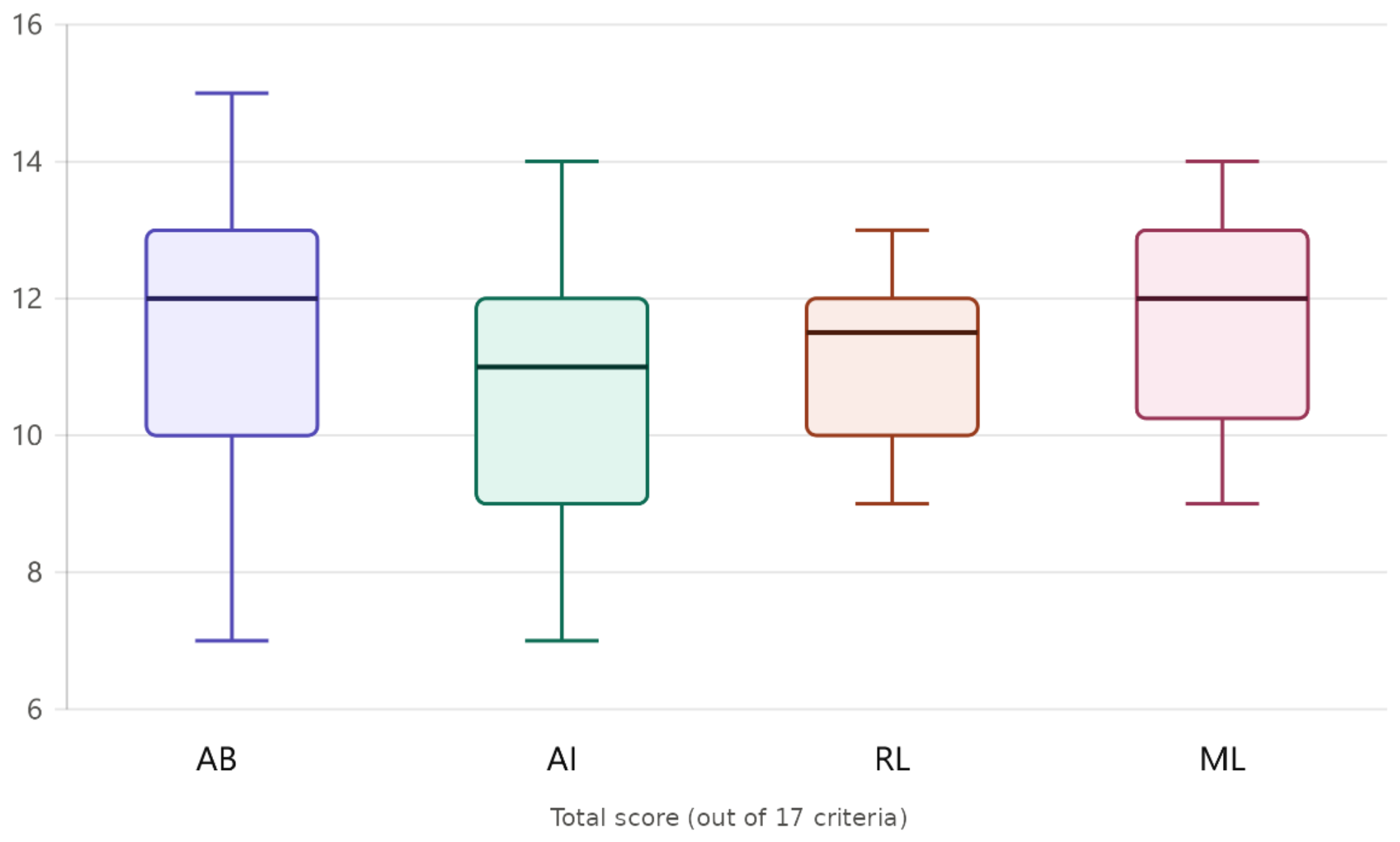

Source: author's own elaboration.

The lowest floor (7) appears in both AI and AB, not in RL or ML; there are specific “*fail* cases” dragging down the minimum in those two groups, whereas RL and ML never drop below 9.

ML and AB share the highest median (12)**,** despite having very different profiles: ML is compact (min 9–max 14, std 1.36) and AB is dispersed (min 7–max 15, std 2.42). They reach the same “midpoint” by opposite paths.

AI has the lowest median (11), consistent with being the group with the lowest mean, confirms that its weakness is not a couple of *outliers*, but a general tendency of the group.

In a min/max analysis per parameter within each group (binary), what is interesting is not the value itself (*pass* or *fail*), but when min = max, that is, when *all* of the group agree (all pass or all fail) on that particular parameter:

RL is the only group with unanimous failures: in r3 and c6, all 10 RL cases fail without exception (0%). This is notable because r3 is almost universal in the rest (88% overall, 100% in ML/AI/AB); RL is not just “lower” there, no case at all meets it.

RL also has 6 parameters with unanimous pass (r4, r5, c9, c10, c11, c12), a lot of polarization: either the whole group passes, or no one does. This goes hand in hand with it being the smallest group (n=10), where it is enough for a majority to share a pattern to reach 100% or 0%.

ML, AI and AB have no parameter with a unanimous failure. There is always at least one case that passes, even in the parameters where the group mean is low (e.g. c9 in AI, 22.6%, still has cases that pass). This suggests that the low rates there reflect real internal variability, not a “broken” parameter for that group.

The three large groups coincide in the unanimous pass of r3 and r4 (always 100%), reinforcing that they are the most “basic” or easiest criteria of the questionnaire to meet.

By way of illustration, the histograms (Figure 8) corresponding to the *pass* parameters are calculated. Two types are seen: a histogram of the total score (0–17) for the 85 records, and below it the same with the score broken down by group, to compare the shapes of the distributions.

Figure 8: Histograms of *pass* parameters.

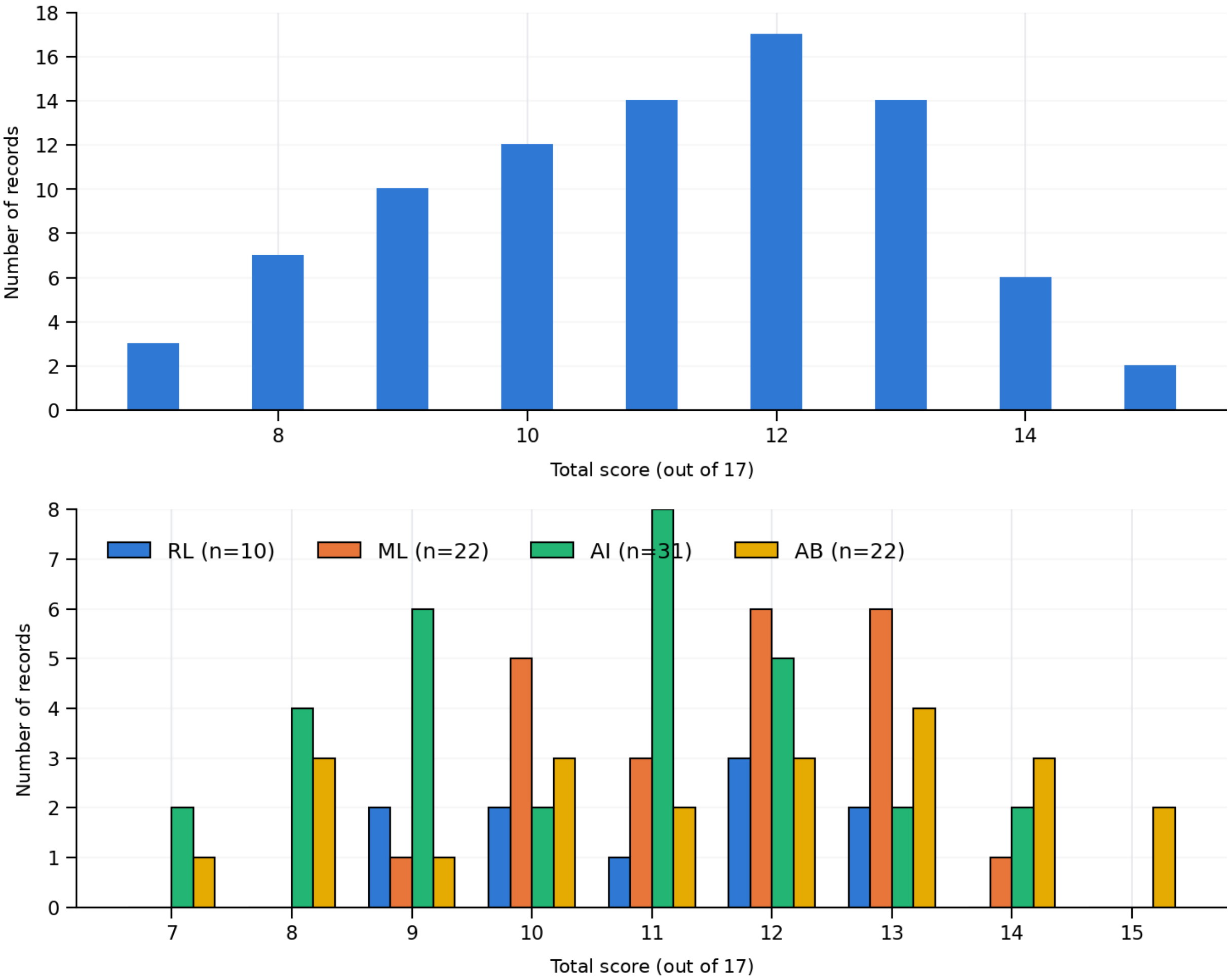

Source: author's own elaboration.

The previous results are visualized: the overall distribution has a bell shape centered on 11-12, while in the breakdown by group it can be seen that RL and ML are more concentrated in the center, and AI and AB have longer tails towards the extremes (7-8 in AI, 14-15 in AB) — consistent with the higher standard deviations we saw earlier for those two groups.

## ON THE SIGNIFICANT DIFFERENCES BETWEEN AB, AI, ML, RL.

Given that the total score is a numerical variable with values between 0 and 17 and there are 4 independent groups, the classic test to determine significant differences is one-way ANOVA. If the assumptions are not met, the non-parametric alternative, Kruskal-Wallis, will be used.

Figure 9: One-way ANOVA

| Source | F | P |
| --- | --- | --- |
| Group (AB, AI, RL, ML) | 2.254 | 0.0883 |

Source: author's own elaboration.

The possible interpretation of Figure 9 is that no statistically significant differences are observed between the groups for $\alpha = 0.05$, although there is a trend close to significance ($p = 0.088$).

Figure 10: Kruskal-Wallis (non-parametric)

| H statistic | P |
| --- | --- |
| 6.426 | 0.0926 |

Source: author's own elaboration.

It is possible to carry out the Kruskal-Wallis test to continue exploring. Figure 10 also detected no significant differences between the four groups ($p = 0.093$).

In conclusion, it can be said that both agree that there are no statistically significant differences between AB, AI, ML and RL at the usual 0.05 level — although the p-value could be considered to be in a “marginal” zone, suggesting a trend that could be confirmed with more data.

## ANALYSIS OF ASSOCIATION BETWEEN THE STUDY VARIABLES

There are two distinct levels of “association” between the variables $V_1$ and $V_2$, since the items are binary. An r_score is defined for $V_1$ and a c_score for $V_2$.

The level 1 procedure consists of summing each block per record: r_score (8 r parameters, except r4, which is constant) and c_score (9 c parameters), and the correlation between the two was tested.

Figure 11: r_score vs c_score (aggregate)

| Test | Statistic | p-value |
| --- | --- | --- |
| Pearson | $r = -0.156$ | 0.155 |
| Spearman (r_score and c_score are not normal, Shapiro $p<0.01$) | $\rho = -0.101$ | 0.357 |
| Chi-square (high/low by median) | $\chi^2 = 0.013$ | 0.908 |

Source: author's own elaboration.

Figure 11 shows that there is no significant association between the totals. Passing more $V_1$ parameters does not predict passing more (or fewer) $V_2$ parameters overall.

Each of the 8 r parameters belonging to $V_1$ is crossed against each of the 9 c parameters belonging to $V_2$. This amounts to 72 pairs, 63 with sufficient variance, and r4 is left out because it is constant. With $p<0.05$ uncorrected, 19 “significant” pairs appear, but with 63 simultaneous tests. That may be expected by chance, so the Bonferroni correction is applied ($\alpha=0.05/63\approx0.0008$). 5 robust pairs survive. Figure 12 shows the level 2 analysis for those 5 robust pairs.

Figure 12: Item by item (phi coefficient + chi-square)

| r | C | Phi | P |
| --- | --- | --- | --- |
| r3 | c6 | 0.43 | <0.001 |
| r5 | c11 | 0.42 | <0.001 |
| r3 | c7 | 0.41 | <0.001 |
| r17 | c13 | 0.41 | <0.001 |
| r17 | c6 | -0.39 | <0.001 |

Source: author's own elaboration.

A key conclusion that can be reached through both levels is that, although the overall r/c totals are not related, there are strong and specific associations at the level of individual items — above all r3, r5 and r17 are the “r” parameters most connected to the c block. Some show relationships in a positive direction, others in a negative one. This probably explains why they cancel out when summed and the aggregate comes out unrelated. r3 and r5 may be related since each of those questions relates to the level of generality of the model, r3 being the general application and r5 its application to the subset. r17 is the one in the survey that deals with the projection relationship of the model. Here it also makes scientific and logical sense for there to be an association between the groups $V_1$ and $V_2$. For a complete study of the correlations of each questionnaire question, a correlation matrix is recommended.

## CORRELATION MATRIX

For the *pass/fail* data (1/0), Phi ($\varphi$) was used as the correlation matrix (Figure 13), which is appropriate because all the variables are binary. In addition, the following are calculated: $\chi^2$, *p-values* and the FDR correction suggested by Benjamini & Hochberg (1995), since many comparisons are made simultaneously.

Figure 13: Correlation matrix

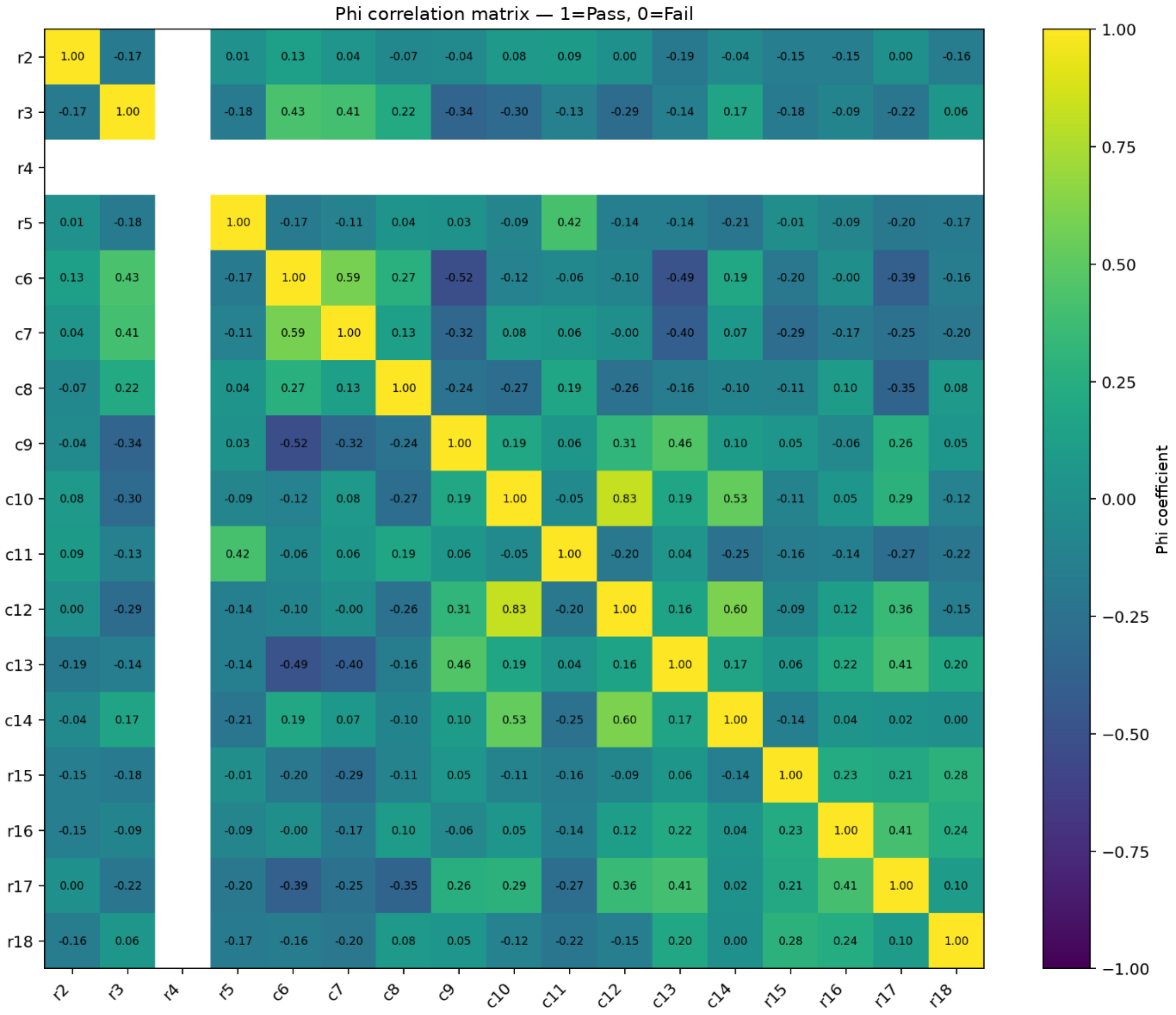

Source: author's own elaboration.

The strongest associations are shown in the following Figure 14:

Figure 14: Parameters with the highest correlation and their FDR.

| **Parameters** | **Phi** | **Adjusted p (FDR)** |
| --- | --- | --- |
| c10 – c12 | 0.828 | $< 0.000001$ |
| c12 – c14 | 0.603 | 0.0000016 |
| c6 – c7 | 0.587 | 0.0000025 |
| c10 – c14 | 0.529 | 0.000032 |
| c6 – c9 | -0.522 | 0.000036 |
| c6 – c13 | -0.487 | 0.000140 |
| c9 – c13 | 0.458 | 0.000413 |
| r3 – c6 | 0.426 | 0.00129 |
| r5 – c11 | 0.421 | 0.00138 |
| r16 – r17 | 0.413 | 0.00171 |

Source: author's own elaboration.

As an example, according to Figure 14 we observe that the parameters c10 ↔ c12 = 0.828 have a very strong positive association: when c10 is *pass*, c12 also tends to be *pass*. This makes sense when it concerns a meticulous scientist or scientists who document the entire construction of the model. It is recalled that c10 and c12 contribute to declaring observations about data handling.

By contrast, in the case of the parameters c6 ↔ c9 = -0.522, a fairly strong negative association can be seen. When one tends to be *pass*, the other tends to be *fail*. c6 is the split of the dataset between test and training; if this is pass then c9, which lists all the preprocessing steps used in the creation of each model, is *fail*. This may make sense only in cases where the model is qualitative or mixed. For example, imputing missing data, normalizing feature values, selecting a subset of rows from the dataset to build the model may not be listed because they are not necessary.

It should be clarified that Figure 14 does not include parameter r4. This is because it has 85/85 values = 1, that is, all cases are Pass. Therefore its correlation is not defined. A constant variable cannot have a Phi correlation because it has no variability. It was left out of the effective calculations instead of producing an artificial value.

## CONCLUSIONS OF THE STUDY

The general objective of this work was to determine the comparability and replicability of computational studies and models published during 2025 in the area of Economic Sciences available in JSTOR, using for this purpose an evaluation framework inspired by the ISO/IEC 23053:2023 standard and adapted from the questionnaire proposed by Kapoor and Narayanan (2023).

Regarding the stated research problem, which concerns whether models based on artificial intelligence (AI), *machine learning* (ML), *reinforcement learning* (RL) and agent-based (AB) models are comparable and replicable with respect to one another, the results allow us to conclude that, in general terms, the answer is **affirmative**. Most of the articles analyzed reached relatively high levels of compliance with the criteria defined for both variables, yielding an overall average of 11.07 passed parameters out of a possible maximum of 17. This suggests that the scientific community analyzed adopts, at least partially, methodological practices compatible with the principles of transparency, documentation and validation promoted by contemporary standards.

In relation to the working hypothesis ($H_0$), which stated that comparability and replicability in computational studies and models published by JSTOR during 2025 in the area of Economic Sciences is high, the results allow us to **not reject it** provisionally, within the limits of the sample studied. Although no group achieved full compliance with the criteria evaluated, most of the parameters showed pass rates above 50%, with particular emphasis on the description of the populations studied (r4), the evaluation procedures (c11) and various aspects related to the methodological control of the models.

However, the study also identified recurring weaknesses. The lowest levels of compliance were observed in aspects related to the justification of the representativeness of the test sets, the explicit prevention of selection biases, temporal documentation for future predictions and some specific components of the experimental documentation. These limitations suggest that the adoption of methodological standards is still incomplete and that there are areas open to improvement in order to strengthen scientific reproducibility.

With regard to the specific objectives, the following is concluded:

SO1: Determine the comparability and replicability of studies and models based on artificial intelligence (AI).

The models classified as AI showed significant strengths in aspects related to the training and test set split, duplicate handling and initial data documentation. However, they showed important weaknesses in the justification of the representativeness of the test sets and in the description of procedures aimed at temporal predictions. These limitations explain why the AI group obtained the lowest overall average (10.39), although remaining within values compatible with acceptable comparability and replicability.

SO2: Determine the comparability and replicability of studies and models based on *machine learning* (ML).

The ML studies were the group with the best average performance (11.64) and the lowest internal dispersion. This indicates a relatively uniform application of the methodological criteria evaluated. Although they do not stand out dramatically on individual parameters, their overall consistency shows that this group exhibits high levels of comparability and replicability.

SO3: Determine the comparability and replicability of studies and models based on *reinforcement learning* (RL).

The RL models exhibited polarized behavior. Some criteria were met by all of the articles analyzed, whereas others showed absolute non-compliance. Nevertheless, the average achieved (11.10) is comparable to that of the other groups. Due to the small sample size ($n = 10$), these conclusions should be interpreted with caution, as small variations could significantly change the observed percentages.

SO4: Determine the comparability and replicability of agent-based (AB) studies and models.

The AB models achieved one of the highest averages (11.45) and simultaneously showed the greatest internal heterogeneity. This result is particularly relevant considering the observations made by Fagiolo et al. (2007) on the historical difficulties of comparing agent-based models. The findings suggest that an important part of those limitations can now be mitigated through the use of standardized methodological frameworks.

From a comparative perspective, the ANOVA and Kruskal-Wallis analyses detected no statistically significant differences between the AI, ML, RL and AB groups. This is one of the most important findings of the study, since it indicates that the differences observed between particular methodological approaches are smaller than the similarities in documentation, validation and scientific communication practices. Consequently, comparability and replicability appear to depend more on the **methodological rigor** applied by researchers than on the family of models used.

Likewise, the analysis of association between variables revealed that replicability ($V_1$) and comparability ($V_2$) are not significantly related when analyzed through aggregate scores. However, strong associations emerged between specific items of both dimensions, which indicates that certain documentation and validation mechanisms simultaneously contribute to improving both the replicability and the comparability of studies. This result supports the usefulness of comprehensive frameworks inspired by international standards such as ISO/IEC 23053:2023.

Finally, this work opens several lines for **future research**. First, it would be advisable to expand the sample by incorporating other publication years, additional academic repositories and disciplines other than Economic Sciences. Second, it would be valuable to analyze the temporal evolution of comparability and replicability to determine whether the adoption of good practices continues to increase. Third, future research could incorporate analyses based on other emerging standards such as: ISO/IEC TR 20226:2025 on Artificial Intelligence and its environmental impact, ISO/IEC 12792:2025, which deals with the transparency taxonomy of systems that use Artificial Intelligence, and/or ISO/IEC TS 6254:2025, which sets out how to interpret AI or ML systems.

In summary, the evidence obtained indicates that the computational studies published in Economic Sciences during 2025 show satisfactory levels of comparability and replicability, supporting the stated hypothesis and suggesting that the adoption of **international methodological standards** constitutes an effective mechanism for strengthening the quality and reliability of scientific research.

## REFERENCES

Benjamini Y, Hochberg Y (1995). "Controlling the false discovery rate: a practical and powerful approach to multiple testing". Journal of the Royal Statistical Society, Series B. 57 (1): 289–300. doi:10.1111/j.2517-6161.1995.tb02031.x.

Claerbout, J. F., & Karrenbach, M. (1992). Electronic documents give reproducible research a new meaning. In *Proceedings of the 62nd Annual International Meeting of the Society of Exploration Geophysicists* (pp. 601–604). Society of Exploration Geophysicists.

Crosetto, P., et al. (2018). Challenges in reproducibility, replicability, and comparability of computational models and tools for neuronal and glial networks, cells, and subcellular structures. *Frontiers in Neuroinformatics, 12*, 20. https://doi.org/10.3389/fninf.2018.00020

Demetrescu, C., Finocchi, I., Ribichini, A., & Schaerf, M. (2022). On computer science research and its temporal evolution. *Scientometrics, 127*, 4913–4938. https://doi.org/10.1007/s11192-022-04445-z

Desai, S., et al. (2025). What is reproducibility in artificial intelligence and machine learning research? *AI Magazine*.

European Committee for Standardization. (2023). *Framework for artificial intelligence (AI) systems using machine learning (ML)* (EN ISO/IEC Standard No. 23053:2023). International Organization for Standardization.

Fagiolo, G., Moneta, A., & Windrum, P. (2007). A critical guide to empirical validation of agent-based models in economics: Methodologies, procedures, and open problems. *Computational Economics, 30*(3), 195–226. https://doi.org/10.1007/s10614-007-9104-4

Henderson, P., Islam, R., Bachman, P., Pineau, J., Precup, D., & Meger, D. (2018). Deep reinforcement learning that matters. *Proceedings of the AAAI Conference on Artificial Intelligence, 32*(1), 3207–3214. https://doi.org/10.1609/aaai.v32i1.11694

Hernández Sampieri, R., Fernández Collado, C., & Baptista Lucio, P. (2014). *Metodología de la investigación* (6th ed.). McGraw-Hill Education.

International Organization for Standardization. (2025). Information technology—Artificial intelligence—Environmental sustainability aspects of AI systems (ISO/IEC TR 20226:2025).

International Organization for Standardization. (2025). Information technology—Artificial intelligence (AI)—Transparency taxonomy of AI systems (ISO/IEC 12792:2025).

International Organization for Standardization. (2025). Information technology—Artificial intelligence—Objectives and approaches for explainability and interpretability of machine learning (ML) models and artificial intelligence (AI) systems (ISO/IEC TS 6254:2025).

JSTOR. (n.d.). *JSTOR retires publisher sales service*. https://about.jstor.org/news/jstor-retires-publisher-sales-service/

Kapoor, S., & Narayanan, A. (2023). Leakage and the reproducibility crisis in ML-based science. *Patterns, 4*(9), 100804. https://doi.org/10.1016/j.patter.2023.100804

Kaufman, S., Rosset, S., & Perlich, C. (2011). Leakage in data mining: Formulation, detection, and avoidance. In *Proceedings of the 17th ACM SIGKDD International Conference on Knowledge Discovery and Data Mining* (pp. 556–563). Association for Computing Machinery. https://doi.org/10.1145/2020408.2020496

Liang, A. (2025). *Using machine learning to generate, clarify, and improve economic models* [Working paper].

Makridakis, S., Assimakopoulos, V., & Spiliotis, E. (2018). Objectivity, reproducibility and replicability in forecasting research. *International Journal of Forecasting, 34*(4), 835–839.

Makridakis, S., Spiliotis, E., & Assimakopoulos, V. (2018). Statistical and machine learning forecasting methods: Concerns and ways forward. *PLOS ONE, 13*(3), e0194889. https://doi.org/10.1371/journal.pone.0194889

OVHcloud. (n.d.). *What is overfitting?* https://us.ovhcloud.com/learn/what-is-overfitting/

Russell, S. J., & Norvig, P. (2021). *Artificial intelligence: A modern approach* (4th ed.). Pearson.

Semmelrock, K., et al. (2025). Reproducibility in machine-learning-based research: Overview, barriers, and drivers. *AI Magazine*.

Zorrilla Arena, S. (1993). *Introducción a la metodología de la investigación*. Aguilar.

## ARTICLES ANALYZED UNDER THE AB CRITERION:

Aubouin, M., Melindi-Ghidi, P., & Nicolaï, J.-P. (2025). Complementarity in household expenditures on fixed and mobile internet in France. Annals of Economics and Statistics, (159), 143-173.

Auray, S., Fuller, D. L., & Lepage-Saucier, N. (2025). Household income, liquidity, and optimal unemployment insurance. Annals of Economics and Statistics, (159), 107-142.

Bialski, P. (2025). Computer says ‘no’: On the materiality of software in organising tech work. Work Organisation, Labour & Globalisation, 19(1), 67-83.

Bonnisseau, J.-M., Le Van, C., & Tran Viet, C. (2025). Incomplete markets with a countable number of states: Equilibrium and no-arbitrage. Annals of Economics and Statistics, (159), 35-78.

Chien, Y., Du, W., & Lustig, H. (2025). Japan's debt puzzle. The Journal of Economic Perspectives, 39(4), 3-26.

Chopard, B., & Musy, O. (2025). Optimal liability rules for combined human-AI health care decisions. Annals of Economics and Statistics, (158), 81-104.

Conti, R. M., & Wosińska, M. E. (2025). The economics of generic drug shortages. The Journal of Economic Perspectives, 39(2), 79-102.

Crossa, M. (2025). Cybertariats in the export-oriented service sector: The case of call centres in Mexico. Work Organisation, Labour & Globalisation, 19(3), 330-354.

Direr, A., & Jones, I. (2025). How do households invest on behalf of their children? Evidence from a robo-advisor. Annals of Economics and Statistics, (160), 73-92.

Duffie, D. (2025). How US treasuries can remain the world's safe haven. The Journal of Economic Perspectives, 39(2), 195-214.

Edgar, S., & Embry, E. (2025). Crafting community resilience in Zambia: An artisan social enterprise case study. Journal of Fair Trade, 6(1), 50-76.

Fudenberg, D. (2025). Philipp Strack, 2024 Clark Medalist. The Journal of Economic Perspectives, 39(1), 225-246.

Gold, J. (2025). Warring siblings: American Marxism and anarchism in the late 19th and early 20th century. Class, Race and Corporate Power, 13(2), Article 1.

Gomez, M. (2025). Macro perspectives on income inequality. The Journal of Economic Perspectives, 39(2), 127-148.

Horn, Z., & Richardson, M. (2025). Digital twins and logistical labour: Models, plans and the inversion of the ‘real’. Work Organisation, Labour & Globalisation, 19(2), 174-189.

Hudis, P. (2025). The political economy of Frantz Fanon’s concept of sociogeny. Review of African Political Economy, 52(186), 513-523.

Iwuoha, V., & Doevenspeck, M. (2025). The coloniality of biometric power: Global digital empire, biometric state and the control of digital subjects in Nigeria. Review of African Political Economy, 52(185), 313-342.

Lopes, T. C., & Marin, L. H. C. (2025). Devouring mainstream economics: Oskar Lange’s war strategy to (def)eat bourgeois political economy. World Review of Political Economy, 16(4), 555-577.

Menuet, M., Minea, A., & Villieu, P. (2025). Increasing returns, balanced-budget rules, and aggregate fluctuations. Annals of Economics and Statistics, (160), 155-182.

Pascu, A. (2025). The logistical colonisation of life: Gender, exploitation, and resistance in the work of Romanian women truck drivers. Work Organisation, Labour & Globalisation, 19(3), 315-329.

Sörensen, J. S. (2025). Humanitarian permanence: The political economy of South Sudan’s reign of insecurity. Review of African Political Economy, 52(183), 83-100.

Ye, L., & Shivji, I. (2025). Issa Shivji. Review of African Political Economy, 52(185), 385-404.

## ARTICLES ANALYZED UNDER THE AI CRITERION:

Barnay, T., Jusot, F., & Wittwer, J. (2025). Special issue in health economics. Annals of Economics and Statistics, (158), 1-6.

Barnes, T., O’Neill, C., & Kelly, L. (2025). New worlds of logistical labour: Spaces, places, technologies, workers. Work Organisation, Labour & Globalisation, 19(2), 127-139.

Brandenburg, A., Le Texier, T., & Malin, É. (2025). Stratégies de licence d’un algorithme d’intelligence artificielle dans un contexte de relations verticales. Revue économique, 76(2), 143-174.

Chatelain, J.-B., & Menuet, M. (2025). The European Research Group in Money, Banking and Finance: Forty years of fostering research. Annals of Economics and Statistics, (160), 1-14.

Chopard, B., & Musy, O. (2025). Optimal liability rules for combined human-AI health care decisions. Annals of Economics and Statistics, (158), 81-104.

Deffains, B., & Fluet, C. (2025). Algorithmes de prise de decisión : Responsabilité du producteur et défis de l’intelligence artificielle. Revue économique, 76(1), 35-62.

Ding, X., Weng, Z., & Shang, Z. (2025). Political economy vs economics in a turbulent multipolar world: A review of the 17th forum of the World Association for Political Economy. World Review of Political Economy, 16(1), 137-160.

van Doorn, N., Beerepoot, N., Kitamura, M., & Piukovici-Karadag, S. (2025). Continuity and change: Reflections on over a decade of research on platform-mediated gig work. Work Organisation, Labour & Globalisation, 19(3), 506-514.

Dynan, K., & Elmendorf, D. (2025). Putting US fiscal policy on a sustainable path. The Journal of Economic Perspectives, 39(4), 27-48.

Gnisa, F. (2025). Tech workers as producers of technology in digital capitalism: Towards a revitalised conceptual framing of technical experts in social conflicts. Work Organisation, Labour & Globalisation, 19(1), 31-49.

Griffin, J. M., Hirschey, N., & Kruger, S. (2025). Why is the fragmented municipal bond market so costly to investors and issuers? The Journal of Economic Perspectives, 39(2), 235-260.

Hassan, T. A., Hollander, S., Kalyani, A., van Lent, L., Schwedeler, M., & Tahoun, A. (2025). Text as data in economic analysis. The Journal of Economic Perspectives, 39(3), 193-220.

Horn, Z., & Richardson, M. (2025). Digital twins and logistical labour: Models, plans and the inversion of the ‘real’. Work Organisation, Labour & Globalisation, 19(2), 174-189.

Hossain, N. (2025). Transforming work organisation in automotive groups: Towards new freedoms or hidden compulsion to control? Work Organisation, Labour & Globalisation, 19(1), 105-120.

Iancu, M., & Hughes, K. (2025). Spatial differentiation in the gig economy: Factors determining local articulations of a global phenomenon. Work Organisation, Labour & Globalisation, 19(3), 421-442.

Krzywdzinski, M., Pfeiffer, S., Kuhlmann, M., Ottaiano, M., Heinlein, M., Ritter, T., Neumer, J., & Huchler, N. (2025). An uncertain elite: Professional differences and similarities between engineers and tech workers in times of digital transformation. Work Organisation, Labour & Globalisation, 19(1), 84-104.

Langlais, É., & Li, N. (2025). Which liability laws for robots? Revue économique, 76(1), 13-34.

Li, S., & Faure, M. (2025). Does the EU need an Artificial Intelligence Liability Directive? Insights from the economics of federalism. Revue économique, 76(1), 115-139.

Lopes, T. C., & Marin, L. H. C. (2025). Devouring mainstream economics: Oskar Lange’s war strategy to (def)eat bourgeois political economy. World Review of Political Economy, 16(4), 555-577.

Macheda, F., & Liu, J. (2025). The role of State-Owned Enterprises in promoting high-quality economic development: The case of China. World Review of Political Economy, 16(1), 26-82.

Neilson, B., & Rossiter, N. (2025). The logistical episteme: Tracing the location of warehousing industries in Malaysia. Work Organisation, Labour & Globalisation, 19(2), 229-243.

Niebler, V., Thaa, H., Sieron, S., & Gnisa, F. (2025). Trouble in paradise? Tech work and its discontents. Work Organisation, Labour & Globalisation, 19(1), 7-13.

Niebler, V. (2025). What is a tech worker, really? On the meanings and meaning-making of a term. Work Organisation, Labour & Globalisation, 19(1), 14-30.

O’Neill, C., Kelly, L., Goldenfein, J., Phan, T., & Sadowski, J. (2025). When algorithmic management was new: Engineered standards and the managerial prerogative in Australia. Work Organisation, Labour & Globalisation, 19(2), 244-260.

Paitaridis, D., & Tsoulfidis, L. (2025). Revisiting the estimations of the rate of profit for the US economy: Does the measure of gross capital stock matter? World Review of Political Economy, 16(4), 486-508.

Rodríguez-Ruiz, J. G. (2025). Digitalización y crecimiento económico en México: un análisis con modelos de panel dinámico (2015-2023). Problemas del Desarrollo. Revista Latinoamericana de Economía, 56(223), 29-60.

Ryo, E., Chacón, J. M., & Menjívar, C. (2025). Criminalization of immigration. RSF: The Russell Sage Foundation Journal of the Social Sciences, 11(3), 282-343.

Shin, W., & Choi, C. (2025). Evolutionary State-Private Partnerships in the Electronics Global Value Chain (GVC) of the Asian Developmental State. Journal of Economic Integration, 40(4), 605-630.

Steinhoff, J., Posada, J., & Delfanti, A. (2025). Remote robotics, or the digital re-embodiment of labour. Work Organisation, Labour & Globalisation, 19(2), 278-290.

Taylor, T. (2025, Winter). Recommendations for further reading. The Journal of Economic Perspectives, 39(1), 247-254.

Taylor, T. (2025, Fall). Recommendations for further reading. The Journal of Economic Perspectives, 39(4), 237-244.

## ARTICLES ANALYZED UNDER THE ML CRITERION:

Bialski, P. (2025). Computer says ‘no’: On the materiality of software in organising tech work. Work Organisation, Labour & Globalisation, 19(1), 67-83.

Bondoux, J., Barnay, T., Jusot, F., & Renaud, T. (2025). How does disability affect incomes? An empirical study on older European workers. Annals of Economics and Statistics, 158, 45-80.

Brandenburg, A., Le Texier, T., & Malin, É. (2025). Stratégies de licence d’un algorithme d’intelligence artificielle dans un contexto de relations verticales. Revue économique, 76(2), 143-174.

Charles, L., Delcey, T., Giraud, Y., & Ledezma, I. (2025). La Revue économique (1950-2025), une perspective quantitative. Revue économique, 76(3), 363-414.

Chopard, B., & Musy, O. (2025). Optimal liability rules for combined human-AI health care decisions. Annals of Economics and Statistics, 158, 81-104.

Deffains, B., & Fluet, C. (2025). Algorithmes de prise de décision: Responsabilité du producteur et défis de l’intelligence artificielle. Revue économique, 76(1), 35-62.

Escamilla García, Á. A., & Cerón, A. M. (2025). Urgent returns: The link between family and the remigration intentions of deported Central Americans in an era of border externalization. RSF: The Russell Sage Foundation Journal of the Social Sciences, 11(4), 196-216.

Fajeau, M. (2025). The interplay of public and private debts: Evidence on business cycles and growth. Annals of Economics and Statistics, 160, 93-154.

Gnisa, F. (2025). Tech workers as producers of technology in digital capitalism: Towards a revitalised conceptual framing of technical experts in social conflicts. Work Organisation, Labour & Globalisation, 19(1), 31-49.

Hassan, T. A., Hollander, S., Kalyani, A., van Lent, L., Schwedeler, M., & Tahoun, A. (2025). Text as data in economic analysis. The Journal of Economic Perspectives, 39(3), 193-220.

Horn, Z., & Richardson, M. (2025). Digital twins and logistical labour: Models, plans and the inversion of the ‘real’. Work Organisation, Labour & Globalisation, 19(2), 174-189.

Imbens, G. W., & Xu, Y. (2025). Comparing experimental and nonexperimental methods. The Journal of Economic Perspectives, 39(4), 173-202.

Junianto, F. H., Fernandes, A. A. R., Solimun, S., & Astuti, A. B. (2025). Monte Carlo-based Bayesian path analysis for modeling indirect financial effects on literacy in emerging markets. Journal of Economic Integration, 40(4), 677-696.

Kirksey, J. J., & Sattin-Bajaj, C. (2025). Future, interrupted: Examining the impact of a large worksite enforcement operation on students’ educational and workforce pathways. RSF: The Russell Sage Foundation Journal of the Social Sciences, 11(4), 123-141.

Krzywdzinski, M., Pfeiffer, S., Kuhlmann, M., Ottaiano, M., Heinlein, M., Ritter, T., Neumer, J., & Huchler, N. (2025). An uncertain elite: Professional differences and similarities between engineers and tech workers in times of digital transformation. Work Organisation, Labour & Globalisation, 19(1), 84-104.

Law, T. (2025). Unpacking the politics of the US deportation system. RSF: The Russell Sage Foundation Journal of the Social Sciences, 11(4), 49-76.

Liscow, Z. (2025). Getting infrastructure built. The Journal of Economic Perspectives, 39(1), 151-180.

Matthews, D., & Krueger, A. O. (2025). Interview with Anne O. Krueger. The Journal of Economic Perspectives, 39(3), 107-126.

Niebler, V. (2025). What is a tech worker, really? On the meanings and meaning-making of a term. Work Organisation, Labour & Globalisation, 19(1), 14-30.

Rymon, Y. (2025). Universal basic income: Ideological debate and evidence from Iran, Alaska, and Switzerland. World Review of Political Economy, 16(2), 281-309.

Scolari, C. A., Guerrero-Pico, M., Piña, M., & Pires, F. (2025). Riders on the road: An interface-centred analysis of the delivery platform workforce in Spain. Work Organisation, Labour & Globalisation, 19(3), 443-462.

Steinhoff, J., Posada, J., & Delfanti, A. (2025). Remote robotics, or the digital re-embodiment of labour. Work Organisation, Labour & Globalisation, 19(2), 278-290.

## ARTICLES ANALYZED UNDER THE RL CRITERION:

Bennett, C., Graves, V., & Meadows, B. (2025). ICE at the Door, Tests on the Floor: Student Achievement and Local Immigration Enforcement. RSF: The Russell Sage Foundation Journal of the Social Sciences, 11(4), 104–122. https://doi.org/10.7758/RSF.2025.11.4.05.

Calabrese, L. (2025). Chinese capital and economic transformation in Africa: what has changed after Covid-19? Review of African Political Economy, 52(184), 245–258. https://doi.org/10.62191/ROAPE-2025-0013.

Edgar, S., & Embry, E. (2025). Crafting community resilience in Zambia: An artisan social enterprise case study. Journal of Fair Trade, 6(1), 50–76. https://doi.org/10.13169/jfairtrade.6.1.0005.

Fajeau, M. (2025). The Interplay of Public and Private Debts: Evidence on Business Cycles and Growth. Annals of Economics and Statistics, (160), 93–154. https://doi.org/10.2307/48857614.

Herd, P., & Moynihan, D. (2025). Administrative Burdens in the Social Safety Net. The Journal of Economic Perspectives, 39(1), 129–150. https://doi.org/10.1257/jep.20231394.

Hossain, N. (2025). Transforming work organisation in automotive groups: Towards new freedoms or hidden compulsion to control? Work Organisation, Labour & Globalisation, 19(1), 105–120. https://doi.org/10.13169/workorgalaboglob.19.1.0105.

Macheda, F., & Liu, J. (2025). The Role of State-Owned Enterprises in Promoting High-Quality Economic Development: The Case of China. World Review of Political Economy, 16(1), 26–82. https://doi.org/10.13169/worlrevipoliecon.16.1.0026.

Scolari, C. A., Guerrero-Pico, M., Piña, M., & Pires, F. (2025). Riders on the road: An interface-centred analysis of the delivery platform workforce in Spain. Work Organisation, Labour & Globalisation, 19(3), 443–462. https://doi.org/10.13169/workorgalaboglob.19.3.0007.

Virtová, T. (2025). ‘My selfish need to do good’: The solutionist work ethic in Czech emerging ethical enterprises. Work Organisation, Labour & Globalisation, 19(3), 379–397. https://doi.org/10.13169/workorgalaboglob.19.3.0004.

Wulansari, A. D. (2025). Practising being precarious workers: State, policy and the labour regime in Indonesian academic internships. Work Organisation, Labour & Globalisation, 19(3), 355–378. https://doi.org/10.13169/workorgalaboglob.19.3.0003.

## DATABASE AND R CODE:

von Matuschka, C. D. ‘Aoliken’. (2026). *ISOframework* [Software]. GitHub. https://github.com/Aoliken/ISOframework